\documentclass[11pt,letterpaper]{article}
\usepackage[letterpaper,textwidth=6.32in,textheight=9.05in,centering,headheight=14pt,headsep=16pt,footskip=29pt]{geometry}
\usepackage{amsmath,amssymb,amsthm,mathtools}
\usepackage{microtype,booktabs,enumitem,fancyhdr}
\usepackage{tikz}
\definecolor{link}{RGB}{15,68,106}
\definecolor{sea}{RGB}{0,100,96}
\definecolor{warm}{RGB}{160,72,20}
\usepackage[colorlinks=true,linkcolor=link,citecolor=sea,urlcolor=link,
 pdfauthor={Sean Yaw},pdftitle={A Cube-Root Approximation Bound for Nonpreemptive Machine Minimization},
 pdfkeywords={machine minimization, approximation algorithms, scheduling, LP rounding}]{hyperref}
\newcommand{\doi}[1]{\href{https://doi.org/#1}{\nolinkurl{doi:#1}}}
\setlist{itemsep=3pt,topsep=5pt,leftmargin=1.8em}
\setlist[itemize]{label=$\bullet$}

\newtheorem{theorem}{Theorem}
\newtheorem{lemma}{Lemma}
\newtheorem{corollary}{Corollary}

\theoremstyle{definition}
\newtheorem{definition}{Definition}

\newcommand{\OPT}{\mathrm{OPT}}

\title{\vspace{-3.5em}\bfseries\Large A Cube-Root Approximation Bound for\\[3pt] Nonpreemptive Machine Minimization}
\author{
    Sean Yaw\\
    School of Computing\\
    Montana State University\\
    Bozeman, MT, USA\\
    \texttt{sean.yaw@montana.edu}
}
\date{December 7, 2026}
\begin{document}
\maketitle
\begin{abstract}
In the nonpreemptive machine minimization problem, each of $n$ jobs must run without interruption for its processing time between its release time and deadline.
The objective is to schedule all jobs using the fewest number of identical machines.
We present a deterministic polynomial-time $O((\log n/\log\log n)^{1/3})$-approximation algorithm, improving the $O((\log n/\log\log n)^{1/2})$ approximation ratio of Chuzhoy, Guha, Khanna, and Naor (FOCS 2004).
We achieve this improvement by allowing jobs from different levels of a decomposition of the scheduling horizon to share machines.
To do so, we use a linear program to control the combined peak load across levels and then round the fractional assignments for all levels together.
\end{abstract}

\section{Introduction}
In the nonpreemptive machine minimization problem, we consider a set of $n$ jobs to be scheduled on identical machines.
Each job $j$ has a release time $r_j$, a deadline $d_j$, and a processing time $p_j$, where $0 < p_j \leq d_j-r_j$.
Job $j$ must be scheduled for $p_j$ consecutive units of time within its window $W_j=[r_j,d_j)$.
Each machine can process at most one job at a time.
We consider the offline version of the problem, in which all jobs are known in advance and each job may start at any time in $[r_j,d_j-p_j]$.
The objective is to minimize the number of machines required to schedule all jobs. 
We denote this minimum by $\OPT$.

Chuzhoy, Guha, Khanna, and Naor~\cite{CGKN} obtained an $O((\log n/\log\log n)^{1/2})$-approximation algorithm by combining two complementary approaches. 
The first uses a recursive linear programming relaxation to construct a schedule using $O(\OPT^2)$ machines, providing a good approximation when $\OPT$ is small. 
The second uses standard randomized rounding~\cite{RT} and Chernoff bounds to obtain a stronger approximation guarantee when $\OPT$ is large.

Chuzhoy and Codenotti~\cite{CC} subsequently proposed a constant-factor approximation algorithm for nonpreemptive machine minimization.
However, the authors later identified an error in their analysis that invalidates the claimed approximation guarantee~\cite{erratum}.
Stronger approximation guarantees have since been obtained under speed augmentation~\cite{ILMT} and for instances with restrictions on job processing times~\cite{MS}.
Nevertheless, the approximation ratio of Chuzhoy et al.~\cite{CGKN} has remained the best known for the general problem for over two decades.

In this work, we improve upon the recursive LP approach of Chuzhoy et al.~\cite{CGKN}, reducing the exponent in the overall approximation ratio from $1/2$ to $1/3$.

\begin{theorem}\label{thm:main}
There exists a deterministic polynomial-time $O((\log n/\log\log n)^{1/3})$-approximation algorithm for nonpreemptive machine minimization.
\end{theorem}

The machine minimization problem admits a natural integer linear programming (ILP) formulation. 
Since jobs may start at any feasible time within their window $W_j$, there are infinitely many possible execution intervals for each job with $p_j < d_j - r_j$. 
We use the discretization of Chuzhoy et al.~\cite[Appendix~A]{CGKN}.
Let $G$ contain all release times and deadlines, together with the endpoints of the execution intervals selected by their one-machine greedy schedule.
For each job $j$, define its set of candidate execution intervals by:
\[
    \mathcal I_j
    = \bigl\{[a,a+p_j) : a\in G,\ r_j\le a,\ a+p_j\le d_j\bigr\}
\]
In the comparison schedule of Chuzhoy et al., each remaining job occupies an interval obtained by rounding its endpoints outward to the grid.
This interval lies within the job's window and has length at least $p_j$.
Keeping its left endpoint and shortening it to length $p_j$ therefore gives a candidate execution interval without increasing the load at any
time. 
The greedy placements are themselves candidates. 
Thus the bound of $2\mathrm{OPT}+1$ machines from the discretization applies to these candidate sets.

Let $x_{jI}$ indicate whether job $j$ is scheduled in interval $I\in\mathcal{I}_j$. 
Let $z$ denote the number of machines used. 
The resulting ILP is
\begin{alignat*}{2}
    \min \quad & z \\[0.5em]
    \text{s.t.} \quad
    & \sum_{I\in\mathcal{I}_j} x_{jI} = 1,
    && \quad \forall j \\
    & \sum_j \sum_{\substack{I\in\mathcal{I}_j \\ t\in I}} x_{jI} \leq z,
    && \quad \forall t\in\mathcal{T} \\
    & x_{jI} \in \{0,1\},
    && \quad \forall j,\ I\in\mathcal{I}_j \\
    & z \in \mathbb{Z}_{\geq 1}.
\end{alignat*}

The first constraint ensures that each job is scheduled exactly once, while the second ensures that at most $z$ jobs execute simultaneously. 
It suffices to enforce the second constraint at times in $\mathcal{T}$, since the load can increase only when a job begins execution. 
Relaxing the integrality constraints yields the natural linear programming (LP) relaxation. 
Chuzhoy et al.~\cite{CGKN} showed that the natural LP relaxation for continuous machine minimization has an integrality gap of $\Theta(\log n/\log\log n)$, motivating the development of a stronger relaxation.

\subsection{The Approach of Chuzhoy et al.}
Chuzhoy et al.~\cite{CGKN} strengthened the natural LP
relaxation by incorporating lower bounds on the number
of machines required within individual regions of the
scheduling horizon.
To illustrate the underlying idea, suppose that the jobs whose windows are fully contained in some region $T'$ of the scheduling horizon require at least three machines. 
Any job whose window extends beyond $T'$ and whose scheduled execution interval contains $T'$ must occupy an additional machine, since it is necessarily running whenever the three machines are simultaneously needed.

To reduce the continuous scheduling problem to one with a finite set of candidate execution intervals, Chuzhoy et al. construct a polynomial-sized set of time points $\mathcal{P}$.
They consider every region $T=[a,b)$ with $a,b\in \mathcal{P}$ and $a<b$. 
Thus, regions may overlap or be nested.
For each such region $T$, let $J(T)$ denote the set of jobs whose windows are contained in $T$, and let $m(T)$ denote a lower bound on the number of machines required to schedule $J(T)$.
When solving the LP relaxation for $J(T)$, Chuzhoy et al. incorporated the following additional family
of constraints to account for the machine requirements
of nested regions $T'\subsetneq T$:
\[
    \sum_{j\in J(T)\setminus J(T')}
    \sum_{\substack{I\in\mathcal{I}_j \\ T'\subseteq I}}
    x_{jI}
    \leq z-m(T'),
    \quad \forall T'\subsetneq T
\]
The outer summation considers jobs whose windows are contained in $T$ but extend beyond $T'$ and the inner summation considers only those execution intervals that contain $T'$ in its entirety.
Thus, in the ILP, the left-hand side counts the number of such jobs executing for the entire duration of $T'$, while in the LP relaxation it represents their corresponding fractional load.
In any integral schedule, the jobs in $J(T')$ require at least $m(T')$ machines simultaneously at some point within $T'$. 
Consequently, at most $z-m(T')$ machines are available for jobs outside $J(T')$ that execute for the entire duration of $T'$.

For each region $T$, Chuzhoy et al. solved the relaxed LP that is restricted to the jobs in $J(T)$ and set $m(T)$ to the ceiling of its optimal fractional objective value.
Since the optimal fractional objective value is a lower bound on the optimal integer objective value, setting $m(T)$ in this fashion provides a lower bound on the number of machines required for $J(T)$.
Since this LP depends on the values of $m(T')$ for all proper subregions $T'\subsetneq T$, these values can be computed using dynamic programming by processing regions in order of increasing size.
The final LP, corresponding to the entire scheduling horizon, includes all $n$ jobs.

Having computed the fractional solutions, Chuzhoy et al. construct an integral schedule through a top-down recursive procedure, beginning with the entire scheduling horizon.
For each region $T$ encountered during the recursion, they greedily construct a collection $\mathcal{S}(T)$ of disjoint subregions of $T$ based on the endpoints of execution intervals with positive fractional assignments in the corresponding LP solution.
Jobs whose windows are contained in one of these subregions are scheduled recursively. 
The remaining jobs are scheduled using a deterministic rounding procedure that exploits the relationship between their fractional assignments and the boundaries of the constructed subregions.

The construction of $\mathcal{S}(T)$ guarantees two important properties.
First, each $T'\in\mathcal{S}(T)$ satisfies $m(T')<m(T)$.
Second, every execution interval with positive fractional assignment for a job scheduled at the current level overlaps at most two members of $\mathcal{S}(T)$.
This latter property enables Chuzhoy et al. to schedule these jobs using $O(m(T))$ machines.
Since the regions in $\mathcal{S}(T)$ are disjoint, their recursive schedules can reuse the same machines.
However, separate sets of machines are allocated to different levels of the recursion.
With $O(\OPT)$ levels and $O(\OPT)$ machines per level, this yields a schedule using $O(\OPT^2)$ machines.

To obtain their overall approximation guarantee, Chuzhoy et al. combine this result with independent randomized rounding. 
Let $\alpha=(\log n/\log\log n)^{1/2}$.
When $\OPT \leq \alpha$, the recursive approach uses $O(\OPT^2)=O(\alpha \cdot \OPT)$ machines.
When $\OPT > \alpha$, standard Chernoff bounds and a union bound show that independent randomized rounding also yields a schedule using $O(\alpha \cdot \OPT)$ machines with high probability. 
Taking the better of the two schedules therefore yields an $O(\alpha)$-approximation algorithm.

\subsection{Our Approach}
We improve upon the quadratic machine bound of Chuzhoy et al. by allowing jobs from different levels of the recursion to share machines.
The challenge is that the fractional schedules obtained at different levels are computed independently and may all attain their peak load simultaneously.

We reformulate the recursive decomposition of Chuzhoy et al. using a sequence of left-to-right sweeps of the scheduling horizon.
Each sweep identifies a set of cut points that partition the scheduling horizon into disjoint regions.
Using these cut points, we assign each job an integer \emph{rank} between $1$ and $k$, where we show that $k=O(\OPT)$.
The cut points are chosen so that the jobs of each rank $r$ admit a fractional schedule of peak load at most $r$.
Moreover, every execution interval with positive fractional assignment in this schedule overlaps at most two regions of the partition induced by the $r$th sweep.

To reduce the combined peak load across ranks, we exploit the flexibility afforded by each job's execution window.
Consider a job that contributes to the load at a particularly congested time. 
It may be possible to move the job to a less congested portion of its window. 
However, the new execution interval may overlap many regions of the partition associated with the job's rank, destroying the structural property that facilitates rounding.
Our key observation is that the structural property required for rounding can be satisfied using a partition other than the one associated with the job's rank.
Instead, we construct additional partitions of the scheduling horizon that can accommodate these alternative execution intervals. 
We develop a deterministic rounding procedure that, given a fractional schedule of peak load $F$ and $P$ suitable partitions, produces an integral schedule using $O(F+P)$ machines.

This introduces a trade-off between reducing the fractional peak load and limiting the number of partitions required for rounding. 
We formulate a second LP that balances these two objectives. 
We show that a collection of jobs can share a single  additional partition provided that no job's window contains two disjoint windows of other jobs in the collection.
We use the solution to this LP to group jobs into collections satisfying this property, thereby limiting the number of additional partitions required for rounding.

Combining this approach with a derandomized version of independent randomized rounding for sufficiently large values of $k$ yields the approximation guarantee of Theorem~\ref{thm:main}.

\section{Fractional Scheduling}\label{sec:frac_schedule}
In this section, we use a sequence of left-to-right sweeps of the scheduling horizon to partition the jobs into numbered groups, which we call \emph{ranks}.
We then construct a fractional schedule for the jobs of each rank.

As in Chuzhoy et al.~\cite{CGKN}, we consider a polynomial-sized set of time points $\mathcal{P}$.
In our case, $\mathcal{P}$ consists of all release times, deadlines, and endpoints of candidate execution intervals.
As before, a region is an interval $T=[a,b)$ with $a,b\in\mathcal{P}$ and $a<b$.
We refer to a region whose endpoints are consecutive points in $\mathcal{P}$ as an \emph{elementary region}.
Thus, every region is the union of one or more consecutive elementary regions.
Let $N=|\mathcal{P}|-1$ denote the total number of elementary regions, and let $|T|$ denote the number of elementary regions contained in a region $T$.
Observe that $N$ is polynomial in $n$.

We perform a sequence of sweeps, each of which identifies disjoint regions $T$ for which scheduling $J(T)$ requires more than a given number of machines.
We accomplish this by repeatedly testing the feasibility of a strengthened LP relaxation as we expand a region from left to right.
More specifically, during sweep $i$, we fix the number of available machines at $i-1$.
Beginning with the leftmost elementary region, we progressively expand the current region to the right by adding one elementary region at a time.
At each step, we test the feasibility of the strengthened LP relaxation for the jobs whose windows are contained in the current region.
When the LP first becomes infeasible, indicating that at least $i$ machines are required, we record the right endpoint of the current region as a \emph{cut point} and restart the process at the next elementary region.
We repeat this procedure until we reach the end of the scheduling horizon.

We perform successive sweeps, increasing the number of available machines by one between sweeps, until we complete a sweep without identifying any cut points.
Let $k+1$ denote the index of this final sweep, and let $H_i$ denote the set of cut points identified during sweep $i$.

\begin{definition}
We say that a job's window $W_j$ \emph{hits} $H_i$ if there exists a cut point $c\in H_i$ such that $r_j<c\leq d_j$.
Otherwise, we say that $W_j$ \emph{misses} $H_i$.
The \emph{rank} of job $j$ is the integer $r$ such that $r+1$ is the first sweep for which $W_j$ misses $H_{r+1}$.
\end{definition}

Equivalently, a job's rank is the number of consecutive
sweeps, beginning with the first, whose cut points its
window hits.
In Lemma~\ref{lem:rank}, we establish that $k=O(\OPT)$.

\subsection{Strengthened LP Relaxation}\label{sec:relaxation}
To identify cut points during sweep $i$, we repeatedly test whether the jobs whose windows are contained in the current region $T$ admit a fractional schedule using at most $i-1$ machines.
As in Chuzhoy et al.~\cite{CGKN}, we strengthen the natural LP relaxation by incorporating lower bounds on the number of machines required within subregions of $T$.
While Chuzhoy et al. obtain these lower bounds through dynamic programming over regions of increasing size, we obtain them through successive sweeps with an increasing number of available machines.

Whenever the LP relaxation for a region $T$ becomes infeasible during sweep $i$, we say that $T$ is \emph{marked} during sweep $i$.
In Lemma~\ref{lem:rank}, we show that scheduling the jobs in $J(T)$ using their candidate execution intervals requires at least $i$ machines.
Consequently, during subsequent sweeps, we can use this lower bound when testing the feasibility of any region containing $T$.

More formally, during sweep $i$, we solve the following LP feasibility problem for each region $T$ encountered during the sweep:
\begin{alignat*}{2}
    & \sum_{I\in\mathcal{I}_j} x_{jI} = 1,
    && \quad \forall j\in J(T) \\
    & \sum_{j\in J(T)}
      \sum_{\substack{I\in\mathcal{I}_j \\ t\in I}}
      x_{jI} \leq i-1,
    && \quad \forall t\in\mathcal{T}\cap T \\
    & x_{jI} \geq 0,
    && \quad \forall j\in J(T),\ I\in\mathcal{I}_j.
\end{alignat*}
The first constraint ensures that each job in $J(T)$ receives a total fractional assignment of one.
The second constraint ensures that the fractional load at any point in $T$ does not exceed the $i-1$ available machines.
The third constraint ensures that all fractional assignments are nonnegative.

Consider any region $T'\subseteq T$ that was marked during an earlier sweep $\ell<i$.
To incorporate the lower bound established for $J(T')$, we impose the following constraint on the LP for $T$ during sweep $i$:
\begin{equation}\label{eq:cover}
    \sum_{j\in J(T)\setminus J(T')}
    \sum_{\substack{I\in\mathcal{I}_j \\ T'\subseteq I}}
    x_{jI}
    \leq i-1-\ell.
\end{equation}

Recall that during sweep $i$, we have $i-1$ available machines.
If a subregion $T'$ was marked during sweep $\ell$, then scheduling the jobs in $J(T')$ requires at least $\ell$ machines in any integral schedule for the discretized instance.
Constraint~\eqref{eq:cover} therefore limits the fractional load contributed by jobs outside $J(T')$ whose execution intervals contain $T'$ in its entirety to the remaining $i-1-\ell$ machines.

We now establish the validity of the lower bounds obtained during the sweeps and, in doing so, bound the number of sweeps required.
Let $M$ denote the optimal number of machines required for the discretized instance, in which each job $j$ is restricted to the candidate execution intervals in $\mathcal{I}_j$.
By the discretization procedure of Chuzhoy et al.~\cite[Appendix~A]{CGKN}, we have
\begin{equation}\label{eq:discretization}
    \OPT \leq M \leq 3\OPT.
\end{equation}

\begin{lemma}\label{lem:rank}
If a region $T$ is marked during sweep $i$, then scheduling the jobs in $J(T)$ using their candidate execution intervals requires at least $i$ machines.
Consequently, $1\leq k\leq M\leq 3\OPT$, and hence $k=O(\OPT)$.
\end{lemma}

\begin{proof}
Recall that every feasible solution to an ILP is also a feasible solution to its LP relaxation.
Thus, to establish that a region marked during sweep $i$ requires at least $i$ machines, it suffices to show that the additional constraints imposed by~\eqref{eq:cover} do not exclude any feasible integral schedules.

We proceed by induction on $i$.

During the first sweep, no machines are available and there are no constraints of the form~\eqref{eq:cover}.
Thus, a region $T$ encountered during this sweep is marked if and only if $J(T)$ is nonempty, in which case at least one machine is required.

Now suppose the claim holds for all sweeps $\ell<i$, and consider a region $T$ marked during sweep $i$.
Suppose, for the sake of contradiction, that the jobs in $J(T)$ can be scheduled on at most $i-1$ machines using their candidate execution intervals.
Consider any region $T'\subseteq T$ marked during an earlier sweep $\ell<i$.
By the induction hypothesis, the jobs in $J(T')$ require at least $\ell$ machines.
Consequently, at some point within $T'$, at least $\ell$ of these jobs must be executing simultaneously.
Every job in $J(T)\setminus J(T')$ whose scheduled execution interval contains $T'$ must also be executing at that point.
Since only $i-1$ machines are available, there can be at most $i-1-\ell$ such jobs.
Thus, the presumed integral schedule satisfies every constraint of the form~\eqref{eq:cover}, as well as the original assignment and load constraints.
It therefore provides a feasible solution to the LP relaxation, contradicting the fact that $T$ was marked during sweep $i$.

Finally, since all jobs can be scheduled using their candidate execution intervals on $M$ machines, no region can require more than $M$ machines.
Therefore, sweep $M+1$ cannot produce any cut points.
Since the first sweep must produce at least one cut point, we conclude that
\[
    1\leq k\leq M\leq 3\OPT,
\]
and therefore $k=O(\OPT)$.
\end{proof}

\subsection{Constructing Fractional Schedules by Rank}\label{sec:frac_rank}
In the previous subsection, we used the infeasible LPs encountered during the sweeps to establish lower bounds on the number of machines required within individual regions of the scheduling horizon.
We now use the feasible LPs encountered during these same sweeps to construct a fractional schedule for the jobs of each rank.

Recall that if job $j$ has rank $r$, then its window $W_j$ hits each of the sets of cut points $H_1,\ldots,H_r$ and misses $H_{r+1}$.
During sweep $r+1$, we test LP feasibility with $r$ available machines.
Consider a region $T$ marked during sweep $r+1$.
By construction, the LP for $T$ became infeasible upon the addition of its final elementary region.
Consequently, removing this final elementary region from $T$ leaves a region for which the LP was feasible, provided the remaining region is nonempty.

Now consider a job $j$ of rank $r$.
The cut points identified during sweep $r+1$ divide the scheduling horizon into disjoint regions.
Since $W_j$ misses $H_{r+1}$, it must be entirely contained within one of these regions, say $T$.

Furthermore, if $T$ was marked during sweep $r+1$, then $W_j$ cannot overlap the final elementary region of $T$.
Since every job's deadline belongs to $\mathcal{P}$, overlapping this elementary region would imply that $W_j$ extends to the right endpoint of $T$.
This endpoint is a cut point $c$ satisfying $r_j<c\leq d_j$, contradicting the assumption that $W_j$ misses $H_{r+1}$.

Thus, by removing the final elementary region from each region marked during sweep $r+1$ and discarding any resulting empty regions, we obtain a collection of disjoint regions, each of which admits a feasible LP solution with $r$ available machines.
We also include the final unmarked region of the sweep, if one exists, since its LP is feasible as well.
Together, these regions contain the windows of every job of rank $r$.
This observation also establishes that every job receives a rank between $1$ and $k$.
In particular, every job's window must hit $H_1$, since otherwise it would be contained in a region for which the LP was feasible with zero available machines.
Furthermore, every job's window misses $H_{k+1}$, since $H_{k+1}=\emptyset$.

To construct a fractional schedule for the jobs of rank $r$, we use the feasible LP solutions obtained during sweep $r+1$ for the disjoint regions identified above.
For each such region, we retain the fractional assignments of the jobs of rank $r$ and discard the assignments of jobs belonging to other ranks.
Let $\hat{x}_{jI}$ denote the resulting fractional assignment of job $j$ to execution interval $I\in\mathcal{I}_j$, and let $\hat{x}_j$ denote the collection of fractional assignments for job $j$.

We now establish two important properties of these fractional schedules.
The first bounds the peak load contributed by jobs of a given rank.
The second bounds the fractional load contributed by execution intervals that cross multiple cut points identified during an earlier sweep.
We say that an execution interval \emph{crosses} a cut point if the cut point lies strictly between its endpoints.

\begin{lemma}\label{lem:owner}
For each rank $r$, the fractional assignments $\hat{x}_j$ of jobs of rank $r$ have a combined peak load of at most $r$.
Furthermore, for any $\ell\leq r$, the fractional load at any time contributed by execution intervals of rank-$r$ jobs that cross at least two cut points of $H_\ell$ is at most $3(r-\ell)$.
\end{lemma}

\begin{proof}
The fractional assignments $\hat{x}_j$ of jobs of rank $r$ are obtained from feasible LP solutions for disjoint regions during sweep $r+1$.
Since each of these solutions has peak load at most $r$ and the regions are disjoint, their combined peak load is also at most $r$.

To establish the second property, fix a time $t$ and a sweep $\ell\leq r$.
Since the regions from which we obtained the fractional schedule of rank $r$ are disjoint, only one such region can contribute to the load at time $t$.
Let $T$ denote this region, assuming the load at $t$ is positive.

Consider the partition of the scheduling horizon induced by $H_\ell$ (i.e., the regions formed by the cut points of sweep $\ell$).
Let $T_0$ denote the region of this partition containing $t$, and let $T_-$ and $T_+$ denote the immediately preceding and following regions, respectively, when they exist.

Consider an execution interval $I\in\mathcal{I}_j$ of a rank-$r$ job $j$ such that $\hat{x}_{jI}>0$, $t\in I$, and $I$ crosses at least two cut points of $H_\ell$.
There are three cases to consider:
\begin{enumerate}
    \item If $I$ crosses at least two cut points at or before $t$, then it completely contains $T_-$.

    \item If $I$ crosses a cut point at or before $t$ and another after $t$, then it completely contains $T_0$.

    \item If $I$ crosses at least two cut points after $t$, then it completely contains $T_+$.
\end{enumerate}
Thus, every such execution interval completely contains at least one of three regions.

Let $T'$ be one such completely contained region.
Since both endpoints of $T'$ are cut points of $H_\ell$, $T'$ was marked during sweep $\ell$.
Furthermore, $T'\subseteq T$ and $j\in J(T)\setminus J(T')$, since $I$ crosses both endpoints of $T'$.

Recall that the fractional assignments $\hat{x}_j$ for jobs of rank $r$ were obtained during sweep $r+1$.
Consequently, constraint~\eqref{eq:cover} bounds the fractional load contributed by all such execution intervals containing $T'$ by:
\[
    (r+1)-1-\ell=r-\ell
\]

Since there are at most three regions to consider, the total fractional load at time $t$ contributed by these execution intervals is at most $3(r-\ell)$.
\end{proof}

Setting $\ell=r$ in Lemma~\ref{lem:owner} yields the following immediate consequence.

\begin{corollary}\label{cor:crossing}
For every job $j$ of rank $r$, each execution interval $I\in\mathcal{I}_j$ with $\hat{x}_{jI}>0$ overlaps at most two regions of the partition induced by $H_r$ (i.e., the regions formed by the cut points of sweep $r$).
\end{corollary}

\begin{proof}
By Lemma~\ref{lem:owner}, the fractional load contributed by execution intervals of rank-$r$ jobs crossing at least two cut points of $H_r$ is at most $3(r-r)=0$.
Thus, every execution interval $I$ with $\hat{x}_{jI}>0$ crosses at most one cut point of $H_r$ and therefore overlaps at most two regions of the corresponding partition.
\end{proof}

We have now constructed a fractional schedule for the jobs of each rank.
Although each individual schedule has bounded peak load, the schedules of different ranks may attain their peak loads simultaneously.
Consequently, combining these fractional schedules directly gives a peak load bounded by:
\[
    \sum_{r=1}^{k} r
    = \frac{k(k+1)}{2}
    = O(\OPT^2)
\]

In the following section, we develop a method for reducing this combined peak load while preserving enough structure to efficiently round the resulting fractional schedule.

\section{The Approximation Algorithm}\label{sec:algorithm}
In Section~\ref{sec:frac_schedule}, we constructed a fractional schedule for each of the $k$ ranks.
Although these schedules individually possess useful structural properties, combining them directly yields a peak load bounded by $O(\OPT^2)$.
Our objective is to reduce this combined peak load while retaining enough structure to efficiently round the resulting fractional schedule.

Recall that $N$ denotes the number of elementary regions of the scheduling horizon.
Let $\alpha\geq 2$ be the smallest integer satisfying:
\[
    \alpha^{\alpha^3}\geq N
\]
In particular, this choice of $\alpha$ ensures that:
\[
    \log_\alpha N \leq \alpha^3
\]
Since $N$ is polynomial in $n$, we have:
\[
    \alpha=O\left(
        \left(\frac{\log n}{\log\log n}\right)^{1/3}
    \right)
\]

Recall that $M$ denotes the optimal number of machines required for the discretized instance and that $M\leq 3\OPT$.
Consequently, to establish the approximation guarantee of Theorem~\ref{thm:main}, it suffices to construct an integral schedule using $O(\alpha M)$ machines.

As in the approach of Chuzhoy et al.~\cite{CGKN}, we obtain our approximation guarantee by combining two complementary approaches.
We distinguish between two cases based on the value of $k$:

\begin{itemize}
    \item \textbf{Large values of $k$ ($k\geq\alpha^2$).} We employ a derandomized version of independent randomized rounding to construct an integral schedule using $O(\alpha k)$ machines.

    \item \textbf{Small values of $k$ ($k<\alpha^2$).} We exploit the fractional schedules constructed in Section~\ref{sec:frac_schedule} to formulate a second LP that balances the fractional peak load against the number of partitions required for rounding.
    We show that rounding an optimal solution to this LP yields an integral schedule using $O(\alpha M)$ machines.
\end{itemize}

Since $k\leq M$, both cases yield the desired approximation guarantee.

\subsection{Large Values of \texorpdfstring{$k$}{k}}\label{sec:large_k}
Suppose that $k\geq\alpha^2$.
Since sweep $k+1$ produces no cut points, the strengthened LP relaxation for the entire scheduling horizon admits a fractional solution of peak load at most $k$.
We can then apply independent randomized rounding~\cite{RT} to this fractional solution.
Standard Chernoff bounds and a union bound over the $N$ elementary regions yield an integral schedule of peak load
\[
    O(\alpha k+\log_\alpha N)
    = O(\alpha k),
\]
where the equality follows from $\log_\alpha N\leq\alpha^3\leq \alpha k$.
This rounding procedure can be derandomized using the method of conditional expectations~\cite{R}.

Since $k\leq M\leq 3\OPT$, the resulting schedule uses $O(\alpha\OPT)$ machines.

\subsection{Small Values of \texorpdfstring{$k$}{k}}\label{sec:small_k}
We now consider the case where $k<\alpha^2$.
In this case, the guarantee obtained through independent randomized rounding is insufficient to establish our desired approximation ratio in general.

Recall that the fractional assignments $\hat{x}_j$ constructed in Section~\ref{sec:frac_rank} yield a combined peak load bounded by $O(k^2)$.
To improve upon this bound, we would like to redistribute some of the fractional load from particularly congested portions of the scheduling horizon to less congested portions.

However, assigning fractional load to alternative execution intervals introduces a complication.
By Corollary~\ref{cor:crossing}, every execution interval $I$ with $\hat{x}_{jI}>0$ crosses at most one cut point of $H_r$, where $r$ is the rank of job $j$.
An alternative execution interval for the same job may cross arbitrarily many of these cut points, destroying the structural property that facilitates rounding.

Our key observation is that an alternative execution interval may satisfy a similar structural property with respect to a different partition of the scheduling horizon.
We exploit this observation by constructing additional partitions that accommodate these alternative execution intervals.

The following lemma establishes sufficient conditions for efficiently rounding a fractional schedule using a collection of partitions.
We defer its proof to Section~\ref{sec:round}.

\begin{lemma}\label{lem:round}
Suppose we are given a fractional schedule of peak load $F$ and a collection of $P$ sets of cut points.
Suppose further that, for every job $j$ and every execution interval $I$ receiving a positive fractional assignment for that job, there exists a set of cut points $H$ in the collection satisfying both of the following properties:
\begin{enumerate}
    \item The window $W_j$ hits $H$.
    \item The execution interval $I$ crosses at most two cut points of $H$.
\end{enumerate}
Then there exists a deterministic polynomial-time algorithm that constructs an integral schedule using $O(F+P)$ machines.
\end{lemma}

Observe that the fractional schedule constructed in Section~\ref{sec:frac_rank} already satisfies the conditions of Lemma~\ref{lem:round} using the $k$ sets of cut points $H_1,\ldots,H_k$.
Indeed, every job of rank $r$ hits $H_r$, and every execution interval receiving a positive fractional assignment for that job crosses at most one cut point of $H_r$.
Applying Lemma~\ref{lem:round} directly would therefore yield an integral schedule using $O(k^2+k)=O(k^2)$ machines.

Lemma~\ref{lem:round} establishes a trade-off between the peak load of the fractional schedule and the number of partitions required for rounding.
Introducing additional partitions allows us to consider alternative execution intervals that may reduce the fractional peak load, but increases the number of partitions contributing to the machine bound.

Our objective is therefore to construct a fractional schedule and a collection of partitions satisfying the conditions of Lemma~\ref{lem:round} such that
\[
    F=O(M\alpha)
    \qquad\text{and}\qquad
    P=O(M\alpha).
\]
Since $M\leq 3\OPT$, achieving these bounds yields an integral schedule using $O(\alpha\OPT)$ machines, as desired.

\subsubsection{Constructing Additional Partitions}\label{sec:partitions}
We begin by constructing a collection of partitions that accommodates execution intervals spanning relatively few elementary regions compared to the windows of their respective jobs.
Recall that $|T|$ denotes the number of elementary regions contained in a region $T$.
We extend this notation to execution intervals and job windows.
In particular, although all candidate execution intervals of a job $j$ have the same duration $p_j$, they may span different numbers of elementary regions.

Consider partitioning the scheduling horizon from left to right into consecutive regions, each consisting of $g$ elementary regions, except possibly the final region, which may be smaller.
Let $B_g$ denote the set of right endpoints of these regions, including the right endpoint of the scheduling horizon.

Observe that any job $j$ whose window contains at least $g$ elementary regions must hit $B_g$.
Furthermore, any execution interval spanning at most $g$ elementary regions crosses at most one cut point of $B_g$.
Consequently, any candidate execution interval $I\in\mathcal{I}_j$ satisfying:
\[
    |I|\leq g\leq |W_j|
\]
satisfies both conditions of Lemma~\ref{lem:round} with respect to $B_g$.

Constructing such a partition for every possible value of $g$ would allow us to accommodate every candidate execution interval, but could require as many as $N$ additional partitions.
To limit the number of partitions, we instead consider geometrically increasing values of $g$.

Let:
\[
    D=\left\lceil\frac{\alpha^2}{k}\right\rceil
    \qquad\text{and}\qquad
    Q=\alpha^D
\]
For each value
\[
    g\in\{1,Q,Q^2,\ldots,Q^{\lfloor\log_Q N\rfloor}\},
\]
we construct the corresponding set of cut points $B_g$.

Let $P_B$ denote the number of additional partitions constructed in this manner.
By our choice of $\alpha$ and $D$, we have
\begin{align}
    P_B
    &= 1+\lfloor\log_Q N\rfloor \notag\\
    &\leq 1+\frac{\log_\alpha N}{D} \notag\\
    &\leq 1+\frac{\alpha^3}{D} \notag\\
    &\leq 1+k\alpha.
    \label{eq:P}
\end{align}
Thus, we introduce only $O(k\alpha)$ additional partitions.

For each job $j$, let $g_j$ denote the largest power of $Q$ satisfying $g_j\leq |W_j|$.
It follows that
\[
    g_j\leq |W_j|<Qg_j.
\]
By construction, every candidate execution interval $I\in\mathcal{I}_j$ satisfying $|I|\leq g_j$ can be accommodated by the partition corresponding to $B_{g_j}$.

We now distinguish between candidate execution intervals that can be accommodated by the partitions constructed thus far and those that may require additional partitions.

\begin{definition}
A candidate execution interval $I\in\mathcal{I}_j$ for a job $j$ of rank $r$ is called \emph{free} if at least one of the following conditions holds:
\begin{enumerate}
    \item $I$ crosses at most one cut point of $H_r$.
    \item $|I|\leq g_j$.
\end{enumerate}
\end{definition}

An execution interval is free in the sense that assigning fractional load to it requires no additional partitions for rounding.
Such an assignment still contributes to the fractional load of the schedule.

Observe that every execution interval $I$ with $\hat{x}_{jI}>0$ is free by Corollary~\ref{cor:crossing}.
The additional partitions constructed in this subsection allow us to consider alternative execution intervals while retaining this property.
However, restricting our fractional assignments exclusively to free execution intervals may limit our ability to reduce the combined peak load.
We therefore allow assignments to execution intervals that are not free, provided that we can control the number of additional partitions required to accommodate them.

\subsubsection{Balancing Peak Load and the Number of Partitions}\label{sec:balance}
We now formulate a second LP that allows jobs to receive fractional assignments to alternative execution intervals.
Our objective is to simultaneously control the peak fractional load and the number of additional partitions required for rounding.

To motivate the construction of this LP, consider a collection of jobs that require an additional partition.
Ideally, we would like to construct a single set of cut points that satisfies both conditions of Lemma~\ref{lem:round} for every job in the collection.

A potential obstacle arises when one job's window contains several disjoint windows of other jobs.
Since each of these windows must hit a cut point, the partition may require several cut points within the larger window.
Consequently, an execution interval of the job with the larger window may cross too many cut points to satisfy the second condition of Lemma~\ref{lem:round}.
We capture this relationship among job windows with
the following definition:

\begin{definition}
A triple of distinct jobs $(j,i,\ell)$ forms a
\emph{fork} if
\[
    W_i\subseteq W_j,\qquad
    W_\ell\subseteq W_j,\qquad
    W_i\cap W_\ell=\emptyset.
\]
\end{definition}

As we will show, any collection of jobs containing no fork can be accommodated by a single additional partition, regardless of which candidate execution intervals receive positive fractional assignments.
We exploit this observation by using the LP to control how many such collections are required.

Let $y_{jI}$ denote the fractional assignment of job $j$ to candidate execution interval $I$ in our new LP.
For each job $j$, let $\mathcal{F}_j\subseteq \mathcal{I}_j$ denote its set of free execution intervals, and let
\[
    q_j =
    \sum_{I\in\mathcal{I}_j\setminus\mathcal{F}_j}
    y_{jI}
\]
denote the total fractional assignment of job $j$ to execution intervals that are not free.

We introduce a nonnegative variable $v_j$ for each job $j$.
At a minimum, we require $v_j\geq q_j$.
Additionally, whenever $(j,i,\ell)$ forms a fork, we require:
\[
    v_j\geq q_j+\frac{v_i+v_\ell}{2}
\]
Thus, the value of $v_j$ accounts for both the fractional assignment of job $j$ to execution intervals that are not free and the corresponding values of jobs forming forks within its window.

Finally, we introduce a variable $Z$ that bounds both the peak fractional load and the value of every $v_j$.
The resulting LP is:
\begin{alignat*}{2}
    \min \quad & Z \\[0.5em]
    \text{s.t.} \quad
    & \sum_{I\in\mathcal{I}_j} y_{jI}=1,
    && \quad \forall j \\
    & \sum_j
      \sum_{\substack{I\in\mathcal{I}_j\\t\in I}}
      y_{jI}\leq Z,
    && \quad \forall t\in\mathcal{T} \\
    & q_j=
      \sum_{I\in\mathcal{I}_j\setminus\mathcal{F}_j}
      y_{jI},
    && \quad \forall j \\
    & q_j\leq v_j\leq Z,
    && \quad \forall j \\
    & q_j+\frac{v_i+v_\ell}{2}\leq v_j,
    && \quad \forall\text{ forks }(j,i,\ell) \\
    & y_{jI}\geq 0,
    && \quad \forall j,\ I\in\mathcal{I}_j.
\end{alignat*}

The first two constraints ensure that every job receives a total fractional assignment of one and that the peak fractional load does not exceed $Z$.
The remaining constraints allow us to bound the number of additional partitions required to round the resulting fractional schedule.

We use $Z$ to denote the optimal objective value of this LP.
The following lemma establishes how this value translates into a bound on the number of machines required to construct an integral schedule.

\begin{lemma}\label{lem:apply}
Given an optimal solution to the above LP, we can construct an integral schedule using $O(Z+\alpha k)$ machines in deterministic polynomial time.
\end{lemma}

\begin{proof}
We divide the jobs into two groups according to the fraction of their assignment to execution intervals that are not free.

\medskip
\noindent
\textbf{Case 1: $q_j<1/2$.}

More than half of the fractional assignment of job $j$ is to free execution intervals.
We discard all assignments to execution intervals that are not free and normalize the remaining assignments so that they sum to one.
Specifically, for each $I\in\mathcal{F}_j$, we replace $y_{jI}$ with:
\[
    \frac{y_{jI}}{1-q_j}
\]
Since $q_j<1/2$, this increases the fractional assignment to each retained execution interval by a factor of at most two.
By the definition of a free execution interval, every retained assignment satisfies the conditions of Lemma~\ref{lem:round} with respect to one of the $k+P_B$ partitions already constructed.

\medskip
\noindent
\textbf{Case 2: $q_j\geq 1/2$.}

For these jobs, we retain all fractional assignments obtained from the LP.
We partition the jobs in this case into classes according to their values of $v_j$.
Specifically, we assign job $j$ to class:
\[
    a=\lfloor 2v_j\rfloor
\]
Since $1/2\leq q_j\leq v_j\leq Z$, there are at most $\lfloor 2Z\rfloor$ such classes.

We first show that no three jobs belonging to the same class form a fork.
Suppose, for the sake of contradiction, that jobs $j$, $i$, and $\ell$ belong to the same class $a$ and form a fork $(j,i,\ell)$.
By the definition of the classes:
\[
    v_i\geq\frac{a}{2}
    \qquad\text{and}\qquad
    v_\ell\geq\frac{a}{2}
\]
The corresponding fork constraint therefore implies:
\[
    v_j
    \geq q_j+\frac{v_i+v_\ell}{2}
    \geq \frac{1}{2}+\frac{a}{2}
    = \frac{a+1}{2}
\]
Consequently, $\lfloor 2v_j\rfloor\geq a+1$, contradicting the assumption that job $j$ belongs to class $a$.

We now show that all jobs belonging to a single class can be accommodated by one additional partition.
Consider any nonempty class and construct a set of cut points $H$ as follows.
Identify the earliest deadline among the remaining jobs in the class and add this deadline to $H$.
Remove from consideration every job whose release time precedes this deadline.
Repeat this procedure until no jobs remain.

By construction, every job's window hits $H$.
We claim that no job's window hits more than two cut points of $H$.
Suppose, for the sake of contradiction, that the window of some job $j$ hits three cut points $c_1,c_2,c_3$ satisfying:
\[
    r_j<c_1<c_2<c_3\leq d_j
\]

Let $i$ and $\ell$ denote the jobs whose deadlines were selected as cut points $c_2$ and $c_3$, respectively.
Since job $i$ remained under consideration after $c_1$ was selected, we have $r_i\geq c_1$.
Similarly, since job $\ell$ remained under consideration after $c_2$ was selected, we have $r_\ell\geq c_2$.
It follows that:
\[
    r_j<c_1\leq r_i<d_i=c_2
    \leq r_\ell<d_\ell=c_3\leq d_j
\]

Thus, $W_i$ and $W_\ell$ are disjoint windows contained in $W_j$, implying that $(j,i,\ell)$ forms a fork.
This contradicts the fact that all three jobs belong to the same class.
Consequently, every job's window hits at least one and at most two cut points of $H$.
Since every candidate execution interval is contained in its job's window, it can cross at most two cut points of $H$.
Thus, a single additional partition satisfies both conditions of Lemma~\ref{lem:round} for every job in the class.

\medskip
\noindent
\textbf{Combining the two cases.}

The fractional assignments obtained from the LP have peak load at most $Z$.
Since the normalization performed in the first case increases each retained fractional assignment by a factor of at most two, the resulting fractional schedule has peak load at most $2Z$.

Furthermore, the total number of partitions required to accommodate all positive fractional assignments is at most
\[
    k+P_B+\lfloor 2Z\rfloor
    \leq k+1+\alpha k+2Z
    = O(\alpha k+Z),
\]
where the inequality follows from~\eqref{eq:P}.

Applying Lemma~\ref{lem:round} therefore yields an integral schedule using
\[
    O(2Z+k+P_B+\lfloor 2Z\rfloor)
    = O(Z+\alpha k)
\]
machines, as desired.
\end{proof}

Recall that $k\leq M\leq 3\OPT$.
By Lemma~\ref{lem:apply}, establishing that $Z=O(\alpha M)$ is sufficient to obtain an integral schedule using
\[
    O(Z+\alpha k)
    = O(\alpha M)
    = O(\alpha \OPT)
\]
machines in the case where $k<\alpha^2$.

In Section~\ref{sec:bound}, we establish the desired bound on $Z$.
We then present the deterministic rounding procedure and prove Lemma~\ref{lem:round} in Section~\ref{sec:round}.

\section{Bounding the Optimal LP Objective}\label{sec:bound}
In this section, we establish that the optimal objective value $Z$ of the LP introduced in Section~\ref{sec:balance} is $O(M\alpha)$.
Together with Lemma~\ref{lem:apply}, this establishes the desired approximation guarantee for $k<\alpha^2$.

Recall that we have two competing objectives.
We would like to minimize the peak load of the fractional schedule while simultaneously limiting the number of additional partitions required to round it.
To understand the difficulty in satisfying both objectives, consider two possible fractional schedules.
The first is an optimal integral schedule for the discretized instance, in which each job $j$ is assigned an execution interval $Y_j\in\mathcal{I}_j$.
This schedule has peak load $M$, but its execution intervals may require many additional partitions for rounding under our framework.
The second is the fractional schedule constructed in Section~\ref{sec:frac_rank}.
Every execution interval receiving a positive fractional assignment in this schedule is free, but its combined peak load may be as large as $O(k^2)$.

Our analysis combines these two schedules by choosing, for each job $j$, either its execution interval $Y_j$ or its fractional assignment $\hat{x}_j$.
The optimal integral schedule is used in the analysis but the algorithm does not need to compute it.

\subsection{Interpreting the LP as a Two-Player Game}\label{sec:game}
We begin by developing an interpretation of the variables $v_j$ and the constraints associated with forks in the LP.
Recall that $q_j$ denotes the total fractional assignment of job $j$ to execution intervals that are not free.
For each fork $(j,i,\ell)$, the LP requires that:
\[
    v_j \geq q_j+\frac{v_i+v_\ell}{2}
\]
In addition, $v_j\geq q_j$ for every job $j$.

Consider a rooted binary tree in which each node is labeled with a job and every internal node and its two children form a fork.
We refer to such a tree as a \emph{fork tree}.
Since the window of each child is strictly contained in the window of its parent, every root-to-leaf path has finite length.

Beginning at the root of a fork tree, repeatedly select one of the two children uniformly at random until reaching a leaf.
We define the \emph{cost} of the resulting path to be the sum of the $q_j$ values of the jobs visited along the path.
Thus, the cost measures the total fractional assignment to non-free execution intervals among the jobs visited along the path.
For a fixed fractional schedule, the minimum feasible value of $v_j$ is precisely the maximum expected cost of this process over all fork trees rooted at job $j$.
To see this, observe that a fork tree rooted at $j$ may consist of a single node, in which case its cost is $q_j$.
Alternatively, its root may have two children labeled with jobs $i$ and $\ell$ that form a fork with $j$.
In this case, its expected cost is $q_j$ plus the average of the expected costs of its two subtrees.
Maximizing over the possible choices of children and their corresponding subtrees gives exactly the lower bounds imposed on $v_j$ by the LP.

This interpretation allows us to express the LP as a finite two-player zero-sum game.
The first player seeks to minimize the cost of the game by selecting one candidate execution interval for each job.
The second player seeks to maximize the cost by selecting one of the following two types of tests:

\begin{itemize}
    \item \textbf{Load test.}
    Select an elementary region and incur a cost equal to the number of selected execution intervals that contain it.

    \item \textbf{Fork tree test.}
    Select a fork tree and incur a cost equal to the expected number of jobs visited along a random root-to-leaf path whose selected execution intervals are not free.
\end{itemize}

A mixed strategy for the first player specifies a probability distribution over integral assignments of jobs to candidate execution intervals.
Since the expected cost of either type of test depends only on the marginal probability that each job is assigned to each execution interval, any such strategy can be represented by a fractional schedule.
Conversely, any fractional schedule can be realized by independently selecting an execution interval for each job according to its fractional assignment.
For a fixed fractional schedule, the maximum expected cost of a load test is its peak load, while the maximum expected cost of a fork tree test is the largest minimum feasible value of $v_j$ over all jobs $j$.
Consequently, the value of this game is precisely the optimal LP objective value $Z$.

By the minimax theorem, it therefore suffices to show that, for any fixed probability distribution over the two types of tests, there exists a response by the first player with expected cost $O(M\alpha)$.
Importantly, this response may depend on the probability distribution selected by the second player.

\subsection{Choosing a Fractional Assignment for Each Job}\label{sec:response}
Fix an arbitrary probability distribution over the load tests and fork tree tests.
We use this distribution to construct a probability distribution $\mu$ over the elementary regions of the scheduling horizon.
If a load test is selected, we record the elementary region selected by the test.
If a fork tree test is selected, we follow the random root-to-leaf path and record the first elementary region contained in the window of the job at the leaf.
Let $\mu$ denote the resulting probability distribution.
For any region $T$, let $\mu(T)$ denote the probability that the recorded elementary region is contained in $T$.
We refer to $\mu(T)$ as the \emph{mass} of $T$.
Furthermore, let $\pi_j$ denote the probability that a fork tree test is selected and its random root-to-leaf path visits job $j$.
Assigning job $j$ to execution interval $I$ contributes at most $\mu(I)$ to the expected cost of the load tests.
Its contribution to the expected cost of the fork tree tests is zero if $I$ is free and $\pi_j$ otherwise.

We first establish a relationship between the mass of job windows and the probability of visiting their corresponding jobs during a fork tree test.

\begin{lemma}\label{lem:common}
Let $S$ be a collection of jobs whose windows all contain a common elementary region.
If $\mu(W_j)\leq u$ for every $j\in S$, then:
\[
    \sum_{j\in S}\pi_j\leq 4u
\]
\end{lemma}

\begin{proof}
Let $E$ denote an elementary region contained in the window of every job in $S$.

Suppose that a random root-to-leaf path visits a job in $S$.
Since the window of each descendant is contained in the window of its ancestor, the elementary region recorded at the leaf must belong to:
\[
    \bigcup_{j\in S}W_j
\]
Since all of these windows contain $E$, their union is covered by the window with the earliest release time and the window with the latest deadline.
Each of these windows has mass at most $u$.
Thus, the probability of visiting at least one job in $S$ is at most $2u$.

Now suppose that the path has reached a job in $S$.
Since the windows of its two children are disjoint, at most one of them can contain $E$.
Furthermore, once the path reaches a job whose window does not contain $E$, no descendant can belong to $S$.
Consequently, after visiting a job in $S$, the probability of subsequently visiting another job in $S$ is at most $1/2$.
Conditioned on visiting at least one job in $S$, the expected number of jobs visited in $S$ is therefore at most:
\[
    1+\frac{1}{2}+\frac{1}{4}+\cdots=2
\]
Multiplying this bound by the probability of visiting at least one job in $S$ gives:
\[
    \sum_{j\in S}\pi_j\leq 2u\cdot 2=4u
\]
\end{proof}

We now determine which jobs will use their execution intervals from the optimal integral schedule and which will use their fractional assignments from Section~\ref{sec:frac_rank}.
Observe that assigning any subset of jobs to their execution intervals in the optimal integral schedule contributes at most $M$ to the expected cost of the load tests.
Indeed, since at most $M$ execution intervals in this schedule contain any elementary region:
\[
    \sum_j\mu(Y_j)\leq M
\]

We would therefore like to use these execution intervals whenever doing so incurs a sufficiently small cost in the fork tree tests.
We begin by assigning every job $j$ satisfying $|Y_j|\leq g_j$ to its execution interval $Y_j$.
By construction, each such execution interval is free and therefore contributes nothing to the expected cost of the fork tree tests.
Denote the remaining set of jobs as:
\[
    S=\{j:|Y_j|>g_j\}
\]

Before determining how to schedule these jobs, we establish a bound on the total mass of their windows.

\begin{lemma}\label{lem:volume}
The jobs in $S$ satisfy
\begin{equation}\label{eq:volume}
    \sum_{j\in S}\mu(W_j)\leq 2MQP_B.
\end{equation}
\end{lemma}

\begin{proof}
Fix an elementary region $E$ and a block size:
\[
    g\in\{1,Q,Q^2,\ldots,Q^{\lfloor\log_Q N\rfloor}\}
\]
Consider the jobs $j\in S$ for which $E\subseteq W_j$ and $g_j=g$.
Recall that $g_j$ is the largest power of $Q$ that does not exceed $|W_j|$.
Consequently, every such job satisfies:
\[
    g\leq |W_j|<Qg
\]
Since all of these windows contain $E$, their union contains at most $2Qg$ elementary regions.
Furthermore, each of these jobs occupies more than $g$ elementary regions in the optimal integral schedule.
Since at most $M$ jobs execute simultaneously in this schedule, at most
\[
    \frac{M\cdot 2Qg}{g}=2MQ
\]
such jobs can have windows containing $E$.

There are $P_B$ possible values of $g_j$.
Thus, any elementary region is contained in the windows of at most $2MQP_B$ jobs in $S$.
Taking the expectation over an elementary region selected according to $\mu$ gives:
\[
    \sum_{j\in S}\mu(W_j)
    =
    \sum_E\mu(E)
    \left|\{j\in S:E\subseteq W_j\}\right|
    \leq 2MQP_B
\]
\end{proof}

We next identify additional jobs in $S$ that can use their execution intervals from the optimal integral schedule without incurring too large a cost in the fork tree tests.
Consider a job $j\in S$ of rank $r$.
Suppose that there exists a sweep $\ell\leq r$ and a region $C$ formed by the cut points in $H_\ell$ such that $C$ overlaps $W_j$ and:
\begin{equation}\label{eq:heavy_region}
    \mu(W_j)\leq\alpha\mu(C)
\end{equation}
In this case, we assign job $j$ to its execution interval $Y_j$.

To bound the resulting cost of the fork tree tests, fix a sweep $\ell$ and a region $C$ formed by its cut points.
Consider all jobs of rank at least $\ell$ whose windows overlap $C$ and satisfy~\eqref{eq:heavy_region}.
Since each of these jobs has rank at least $\ell$, its window hits $H_\ell$.
Consequently, its window must contain either the first or the last elementary region of $C$.
Otherwise, its window would lie strictly inside $C$ and would miss $H_\ell$.
We can therefore divide these jobs into two collections, each of which shares a common elementary region.
Applying Lemma~\ref{lem:common} to each collection with $u=\alpha\mu(C)$ bounds their total contribution to the expected cost of the fork tree tests by:
\[
    8\alpha\mu(C)
\]

Since the regions formed by the cut points of a given sweep partition the scheduling horizon, their masses sum to one.
Summing over all regions and all $k$ sweeps bounds the expected cost of the fork tree tests by:
\[
    8k\alpha
\]

Finally, for every remaining job $j$, we use its fractional assignment $\hat{x}_j$ from Section~\ref{sec:frac_rank}.
Let $R\subseteq S$ denote this set of jobs.
By Corollary~\ref{cor:crossing}, every execution interval receiving a positive fractional assignment under $\hat{x}_j$ is free.
Thus, these jobs contribute nothing to the expected cost of the fork tree tests.

It remains to bound their contribution to the expected cost of the load tests.

By construction, every job $j\in R$ of rank $r$ satisfies
\begin{equation}\label{eq:survive}
    \mu(W_j)>\alpha\mu(C)
\end{equation}
for every sweep $\ell\leq r$ and every region $C$ formed by the cut points in $H_\ell$ that overlaps $W_j$.
This property has an important consequence.
Among jobs in $R$ whose windows contain a common elementary region, the masses of their windows grow geometrically with their ranks.

\begin{lemma}\label{lem:drop}
Let $i,j\in R$ be jobs of ranks $r$ and $s$, respectively, with $r>s$.
If their windows contain a common elementary region, then
\[
    \mu(W_i)>\alpha\mu(W_j).
\]
\end{lemma}

\begin{proof}
Since job $j$ has rank $s$, its window misses $H_{s+1}$.
Consequently, $W_j$ is entirely contained in some region $C$ formed by the cut points of sweep $s+1$.
Since $W_i$ and $W_j$ contain a common elementary region, $W_i$ overlaps $C$.
Furthermore, $s+1\leq r$.
Therefore, applying~\eqref{eq:survive} to job $i$ and region $C$ gives:
\[
    \mu(W_i)>\alpha\mu(C)\geq\alpha\mu(W_j)
\]
\end{proof}

\subsection{Bounding the Remaining Fractional Load}
\label{sec:remaining_load}

We now bound the expected cost of the load tests contributed by the jobs in $R$.
Specifically, we show that:
\[
    \sum_{j\in R}
    \sum_{I\in\mathcal{I}_j}
    \hat{x}_{jI}\mu(I)
    =O(M+k\alpha)
\]

Recall that Lemma~\ref{lem:owner} bounds the peak load contributed by jobs of rank $r$ by $r$.
Applying this bound independently to each rank would again yield a quadratic bound.
Instead, we group consecutive ranks together and use the cut points associated with the smallest rank in each group to analyze the combined load of the group.
Partition the ranks $1,\ldots,k$ into groups of $\alpha$ consecutive ranks, allowing the final group to contain fewer than $\alpha$ ranks.
If the final group is incomplete, its contribution is at most $k\alpha$, since it contains fewer than $\alpha$ ranks and each rank contributes peak load at most $k$.

Consider a full group of ranks:
\[
    b,b+1,\ldots,b+\alpha-1
\]
We use the regions formed by the cut points in $H_b$ as a common partition for all ranks in this group.
We distinguish between execution intervals that cross at least two cut points in $H_b$ and those that cross at most one.

\paragraph{Execution intervals crossing at least two cut points.}

By Lemma~\ref{lem:owner}, the fractional load at any time contributed by execution intervals of rank-$r$ jobs that cross at least two cut points in $H_b$ is at most $3(r-b)$.
Summing over all ranks in the group gives a combined peak load of at most:
\[
    \sum_{r=b}^{b+\alpha-1}3(r-b)
    =
    \frac{3\alpha(\alpha-1)}{2}
    =O(\alpha^2)
\]

Since there are at most $k/\alpha$ full groups, the total contribution of these execution intervals to the expected cost of the load tests is:
\[
    O\left(\frac{k}{\alpha}\cdot\alpha^2\right)
    =O(k\alpha)
\]

\paragraph{Execution intervals crossing at most one cut point.}

Each remaining execution interval $I$ overlaps at most two regions formed by the cut points in $H_b$.
We account for its contribution separately within each such region $C$.
In particular, the contribution of execution interval $I$ within $C$ is:
\[
    \hat{x}_{jI}\mu(I\cap C)
\]

Let $A=2QP_B$.
We distinguish between two cases based on the mass of the job's window relative to the mass of $C$.

\medskip
\noindent
\textbf{Case 1.} $\mu(W_j)>A\mu(C)$.

In this case:
\[
    \hat{x}_{jI}\mu(I\cap C)
    \leq \hat{x}_{jI}\mu(C)
    \leq \frac{\hat{x}_{jI}\mu(W_j)}{A}
\]
Since each execution interval under consideration overlaps at most two regions of the common partition, its contribution can be counted at most twice.
Furthermore, each job belongs to exactly one group of ranks.
Consequently, summing over all execution intervals and all full groups, the total contribution in this case is at most:
\begin{align*}
    \frac{2}{A}
    \sum_{j\in R}
    \sum_{I\in\mathcal{I}_j}
    \hat{x}_{jI}\mu(W_j)
    &=
    \frac{2}{A}\sum_{j\in R}\mu(W_j)\\
    &\leq
    \frac{2}{A}\sum_{j\in S}\mu(W_j)\\
    &\leq
    \frac{4MQP_B}{A}\\
    &=2M \quad \text{(from Lemma~\ref{lem:volume})}
\end{align*}

\medskip
\noindent
\textbf{Case 2.} $\mu(W_j)\leq A\mu(C)$.

Fix an elementary region $E$ of positive mass and let $C$ denote the region formed by the cut points in $H_b$ that contains $E$.
Consider the jobs in the current group that contribute fractional load to $E$ in this case.
Since each of these jobs has rank at least $b$, it follows from~\eqref{eq:survive} that:
\[
    \alpha\mu(C)<\mu(W_j)\leq A\mu(C)
\]

Select one such job from each rank contributing fractional load to $E$.
The windows of all selected jobs contain $E$.
By Lemma~\ref{lem:drop}, when these jobs are ordered by increasing rank, the mass of each successive window is more than $\alpha$ times that of the preceding window.
Since all of these masses lie between $\alpha\mu(C)$ and $A\mu(C)$, at most
\[
    1+\log_\alpha A
\]
distinct ranks can contribute fractional load to $E$ in this case.

Recall that $Q=\alpha^D$ and, by~\eqref{eq:P},
\[
    P_B\leq 1+k\alpha\leq 1+\alpha^3.
\]
Consequently:
\begin{align*}
    1+\log_\alpha A
    &=1+\log_\alpha(2QP_B)\\
    &=1+D+\log_\alpha(2P_B)\\
    &=O(D)
\end{align*}

Thus, although the group contains $\alpha$ ranks, only $O(D)$ of them can contribute fractional load to any given elementary region of positive mass in this case.
Since the peak load contributed by each rank is at most $k$, the combined load is $O(kD)$.
Taking the expectation over the elementary region selected according to $\mu$ and summing over all full groups yields a total contribution of:
\[
    O\left(\frac{k}{\alpha}\cdot kD\right)
\]
Finally, recalling that
\[
    D=\left\lceil\frac{\alpha^2}{k}\right\rceil
\]
and that $k<\alpha^2$, we have
\[
    D=O\left(\frac{\alpha^2}{k}\right)
\]
Substituting this bound gives:
\[
    O\left(
        \frac{k}{\alpha}
        \cdot k
        \cdot\frac{\alpha^2}{k}
    \right)
    =O(k\alpha)
\]

Combining the two cases with the bounds for execution intervals crossing at least two cut points and for the incomplete group establishes that
\[
    \sum_{j\in R}
    \sum_{I\in\mathcal{I}_j}
    \hat{x}_{jI}\mu(I)
    =O(M+k\alpha).
\]

We can now establish the desired bound on the optimal LP objective value.

\begin{lemma}\label{lem:lp_bound}
For $k<\alpha^2$, the optimal objective value of the LP introduced in Section~\ref{sec:balance} satisfies
\[
    Z=O(\alpha M).
\]
\end{lemma}

\begin{proof}
For any probability distribution over the load tests and fork tree tests, we have constructed a response with the following expected costs.

\begin{itemize}
    \item The jobs assigned to their execution intervals in the optimal integral schedule contribute at most $M$ to the expected cost of the load tests and at most $8k\alpha$ to the expected cost of the fork tree tests.

    \item The jobs assigned according to their fractional assignments from Section~\ref{sec:frac_rank} contribute $O(M+\alpha k)$ to the expected cost of the load tests and nothing to the expected cost of the fork tree tests.
\end{itemize}

Thus, the total expected cost of this response is $O(M+k\alpha)$.
By the minimax theorem,
\[
    Z=O(M+\alpha k)=O(\alpha M),
\]
where the final equality follows from $k\leq M$.
\end{proof}

Combining Lemmas~\ref{lem:apply} and~\ref{lem:lp_bound}, we obtain an integral schedule using
\[
    O(Z+\alpha k)
    =O(\alpha M)
    =O(\alpha \OPT)
\]
machines, where the final equality follows from~\eqref{eq:discretization}.
It remains to establish the rounding guarantee of Lemma~\ref{lem:round}, which we do in the following section.

\section{Rounding Fractional Schedules}\label{sec:round}
In this section, we prove Lemma~\ref{lem:round}.
Recall that we are given a fractional schedule of peak load $F$ and a collection of $P$ sets of cut points.
Each execution interval receiving a positive fractional assignment is associated with a set of cut points such that the window of its corresponding job hits at least one cut point in the set and the execution interval crosses at most two.
Our objective is to construct an integral schedule using $O(F+P)$ machines.
In doing so, we may assign jobs to execution intervals outside their original sets of candidate execution intervals, provided that each job executes for its required processing time within its window.

For each set of cut points, consider the fractional assignments associated with that set.
We refer to each such collection of fractional assignments as a \emph{pool} and each positive fractional assignment within a pool as an \emph{entry}.
Thus, an entry consists of a job, an execution interval, and the fractional assignment of that job to that execution interval.
A job may have entries in multiple pools.
Let $f_g(t)$ denote the fractional load contributed by the entries in pool $g$ at time $t$.
Since the original fractional schedule has peak load $F$, we have
\[
    \sum_{g=1}^{P}f_g(t)\leq F
\]
at every time $t$.

A natural approach would be to round the fractional assignments within each pool independently.
However, this approach presents two difficulties.
First, a job may have its fractional assignment distributed across multiple pools.
Second, the peak loads of different pools may occur at different times, making the sum of their individual peak loads substantially larger than $F$.
To address these difficulties, we first decompose each pool into a collection of fractional schedules of constant peak load, which we refer to as \emph{layers}.
We then round the fractional assignments across all layers simultaneously.

The key property of this decomposition is that, at any time $t$, at most $\lceil f_g(t)\rceil$ layers of pool $g$ have positive fractional load.
Thus, if we can bound the integral load contributed by each such layer by a constant while ensuring that no layer contributes load at a time when it originally had none, the resulting schedule will have peak load:
\[
    O\left(\sum_{g=1}^{P}\lceil f_g(t)\rceil\right)
    =O(F+P)
\]

\subsection{Decomposing Pools into Layers}\label{sec:layers}
Consider a pool $g$.
We construct its layers iteratively, removing the fractional assignments associated with each layer before constructing the next.
Let $f(t)$ denote the remaining fractional load of the pool at time $t$.
Our objective is to extract a layer with fractional load $h(t)$ satisfying
\begin{equation}\label{eq:layer}
    \min\{1,f(t)\}\leq h(t)\leq 2
\end{equation}
at every time $t$.
The lower bound ensures that each iteration removes at least one unit of fractional load wherever possible, while the upper bound ensures that each layer has constant peak load.

To construct such a layer, initially include all remaining entries in the pool.
Consider each entry in turn and decrease its fractional assignment as much as possible while maintaining nonnegativity and the constraints
\[
    h(t)\geq\min\{1,f(t)\}
\]
at every time $t$.
An entry may therefore be split across multiple layers.
We now show that the resulting layer has peak load at most two.

\begin{lemma}\label{lem:layer}
The fractional load $h(t)$ of a layer constructed in this manner satisfies
\[
    h(t)\leq 2
\]
at every time $t$.
\end{lemma}

\begin{proof}
Consider an entry with a positive fractional assignment remaining in the layer.
Since its fractional assignment could not be decreased any further, there must be some time $t'$ within its execution interval at which:
\[
    h(t')=\min\{1,f(t')\}\leq 1
\]
Moreover, this equality continues to hold as subsequent entries are processed, since fractional assignments can only decrease and the lower bound must be maintained.
We refer to such a time $t'$ as a \emph{witness} for the entry.
Fix a time $t$ and consider all entries in the layer whose execution intervals contain $t$.
Choose one witness for each such entry and divide the entries into two groups according to whether their witnesses occur at or before $t$ or after $t$.

Consider the first group.
If this group is nonempty, let $t_1$ denote its latest witness.
Since every execution interval in this group contains both its own witness and $t$, every such execution interval must also contain $t_1$.
Consequently, the combined fractional load of these entries is at most:
\[
    h(t_1)\leq 1
\]

Similarly, if the second group is nonempty, let $t_2$ denote its earliest witness.
Every execution interval in this group contains $t_2$, so their combined fractional load is at most:
\[
    h(t_2)\leq 1
\]

Combining these two bounds gives $h(t)\leq 2$.
\end{proof}

After constructing a layer, we subtract its fractional assignments from the remaining assignments in the pool and repeat the process until no positive fractional assignments remain.

We say that a layer is \emph{active} at time $t$ if its fractional load at $t$ is positive.
By~\eqref{eq:layer}, each iteration either removes at least one unit of fractional load at $t$ or removes all remaining fractional load at $t$.
Consequently, at most $\lceil f_g(t)\rceil$ layers of pool $g$ are active at time $t$.
We next subdivide the regions formed by the cut points associated with each pool.
Within each layer, partition each such region into maximal contiguous intervals of positive fractional load, discarding any intervals of zero fractional load.
We refer to the resulting intervals as \emph{pieces}.
This subdivision allows us to move execution intervals within a piece while ensuring that the corresponding layer remains active throughout the new execution interval.

Consider an entry whose execution interval crosses no cut points of its corresponding pool.
Its execution interval must be entirely contained in a single piece, say $[a,b)$.
Furthermore, since the window of its corresponding job must hit a cut point of the pool, the window must extend to at least one endpoint of the piece.
Consequently, the intersection of the job's window with the piece must be one of the following:

\begin{itemize}
    \item A proper prefix $[a,d_j)$ of the piece.
    \item A proper suffix $[r_j,b)$ of the piece.
    \item The entire piece $[a,b)$.
\end{itemize}

This observation forms the basis of our rounding procedure.

\subsection{Scheduling Jobs at Their Window Endpoints}\label{sec:endpoints}
We first consider jobs for which the available portion of a piece is relatively small compared to their processing time.
For an entry whose execution interval is contained in a piece $[a,b)$, let $q$ denote the duration of the intersection of the job's window with the piece.
We say that the entry is a \emph{tight prefix} if this intersection is a proper prefix of the piece and $p_j>q/2$.
Similarly, we say that the entry is a \emph{tight suffix} if this intersection is a proper suffix of the piece and $p_j>q/2$.
For each job $j$, divide its entries across all pools and layers into three groups:

\begin{enumerate}
    \item Entries corresponding to tight prefixes.
    \item Entries corresponding to tight suffixes.
    \item All remaining entries.
\end{enumerate}

Retain the group with the largest total fractional assignment and discard the other two groups.
Since the original fractional assignments of each job sum to one, the retained group has total fractional assignment of at least $1/3$.
Normalize the retained fractional assignments of each job so that they again sum to one.
This normalization increases each retained fractional assignment by a factor of at most three.
By Lemma~\ref{lem:layer}, the fractional load of each layer is therefore at most six.

If the retained entries of job $j$ are tight prefixes, schedule $j$ as late as possible within its window, assigning it to the execution interval:
\[
    [d_j-p_j,d_j)
\]
Similarly, if its retained entries are tight suffixes, schedule $j$ as early as possible within its window, assigning it to the execution interval:
\[
    [r_j,r_j+p_j)
\]

Observe that every retained entry of such a job can be moved to the same execution interval within its corresponding piece.
Since the retained fractional assignments of the job sum to one, moving all of these fractional assignments to this execution interval schedules the job integrally.
For the purpose of analyzing the resulting load, we continue to count each moved fractional assignment toward the layer from which it originated.
Since these assignments sum to one and now occupy the same execution interval, this accounts exactly for the integral load contributed by the job.

\begin{lemma}\label{lem:endpoints}
The jobs scheduled at their window endpoints contribute a load of at most $18$ to any individual layer at any time.
\end{lemma}

\begin{proof}
Fix a layer, a piece $[a,b)$ within that layer, and a time $t\in[a,b)$.
Consider a tight prefix entry whose execution interval contains $t$ after being moved.
Since the entry was moved as late as possible within its window, its original execution interval began no later than $t$.
If its original execution interval extends beyond $t$, then it originally contained $t$.
Otherwise, its original execution interval ended at or before $t$.
Since the entry is a tight prefix and $t<d_j$, we have:
\[
    p_j>\frac{d_j-a}{2}
    \geq\frac{t-a}{2}
\]
Thus, an execution interval of length $p_j$ contained in $[a,t)$ must contain the midpoint:
\[
    \frac{a+t}{2}
\]

Consequently, every tight prefix entry moved over $t$ originally contained either $t$ or $(a+t)/2$.
A symmetric argument shows that every tight suffix entry moved over $t$ originally contained either $t$ or $(t+b)/2$.
Therefore, the load contributed by all entries moved over $t$ is at most the sum of the fractional loads of the layer before these moves at the three points:
\[
    \frac{a+t}{2},\qquad t,\qquad\frac{t+b}{2}
\]

Since the fractional load at each of these points is at most six, the resulting load is at most $18$.
\end{proof}

\subsection{Selecting Execution Intervals Using Bipartite Matching}\label{sec:matching}
We now consider the jobs for which the third group of entries was retained.
These jobs may have fractional assignments distributed across multiple pools and layers.
Our objective is to select a single entry for each job while controlling the number of entries selected from particular collections within each layer.
To accomplish this, we adapt the bipartite matching construction of Shmoys and Tardos~\cite{ST}.

We first organize the remaining entries into lists.
The following construction is performed separately within each layer:

\begin{enumerate}
    \item \textbf{Entries crossing cut points.}
    For each cut point, construct a list containing all entries for which it is the first cut point crossed by their execution intervals.

    \item \textbf{Entries containing the midpoint of a piece.}
    For each piece $[a,b)$, construct a list containing all entries that cross no cut points, whose job windows contain the entire piece, and whose processing times satisfy:
    \[
        p_j>\frac{b-a}{2}
    \]
    Every execution interval in this list contains the midpoint of the piece.

    \item \textbf{Remaining entries.}
    Every remaining entry has an available prefix or suffix of some piece of duration $q\geq 2p_j$.
    If the job's window contains the entire piece, we treat the piece as an available prefix.

    Within each piece, consider prefix and suffix entries separately.
    Further divide the entries according to their processing times, constructing a list for each integer $i$ containing the entries satisfying:
    \[
        2^i\leq p_j<2^{i+1}
    \]
    Order each such list by nondecreasing available duration $q$.
\end{enumerate}

The entries in the first two types of lists may be ordered arbitrarily.
For each list, arrange its entries consecutively according to their fractional assignments.
Partition the resulting sequence into \emph{slots} of unit fractional assignment, allowing the final slot to contain less than one unit.
If an entry extends across a slot boundary, divide its fractional assignment between the two slots.

Construct a bipartite graph with a vertex for each remaining job on one side and a vertex for each slot across all pools and layers on the other.
Connect a job to a slot if some positive fraction of one of its entries belongs to that slot.

\begin{lemma}\label{lem:matching}
There exists a matching that covers every remaining job.
Furthermore, for any initial segment of a list with total fractional assignment $m$, at most $\lceil m\rceil$ entries from that segment are selected by the matching.
\end{lemma}

\begin{proof}
Consider any subset $S$ of the remaining jobs.
Since the fractional assignments of each job sum to one, the jobs in $S$ collectively contribute $|S|$ units of fractional assignment to their neighboring slots.
Each slot contains at most one unit of fractional assignment.
Consequently, the jobs in $S$ must collectively be adjacent to at least $|S|$ slots.
By Hall's theorem, there exists a matching covering every remaining job.
For each matched job, select an entry of that job contributing positive fractional assignment to its matched slot.

Now consider an initial segment of a list with total fractional assignment $m$.
By construction, its entries contribute positive fractional assignment to at most the first $\lceil m\rceil$ slots of the list.
Since each slot is matched to at most one job, at most $\lceil m\rceil$ entries from this initial segment can be selected.
\end{proof}

For each selected entry belonging to a list of the first or second type, schedule the corresponding job in the execution interval specified by that entry.
We next bound the load contributed by these jobs.

\begin{lemma}\label{lem:fixed_entries}
Within any individual layer, the selected entries belonging to lists of the first and second types contribute a combined load of at most $24$ at any time.
\end{lemma}

\begin{proof}
Consider a list of the first type.
Since all execution intervals in the list cross the same cut point, their total fractional assignment is at most six.
By Lemma~\ref{lem:matching}, at most six entries from this list are selected.

Fix a time $t$ and consider a selected execution interval containing $t$ that crosses at least one cut point.
Recall that every execution interval crosses at most two cut points of its associated pool.
If the first cut point crossed by the execution interval occurs at or before $t$, it must be one of the last two cut points at or before $t$.
Otherwise, the execution interval would cross at least three cut points.
If the first cut point crossed occurs after $t$, it must be the first cut point after $t$.

Consequently, at most three lists of the first type can contribute to the load at $t$, each contributing at most six.
Their combined load is therefore at most $18$.

Now consider a list of the second type.
Since every execution interval in the list contains the midpoint of its corresponding piece, its total fractional assignment is at most six.
Again, Lemma~\ref{lem:matching} implies that at most six entries from the list are selected.
Since the pieces within a layer are disjoint, at most one list of the second type can contribute to the load at $t$.

Combining these bounds gives a total load of at most:
\[
    3\cdot 6+6=24
\]
\end{proof}

\subsection{Scheduling the Remaining Jobs}\label{sec:packing}
It remains to schedule the jobs whose selected entries belong to lists of the third type.
Each such entry has an available prefix or suffix of duration at least twice its processing time.
This flexibility allows us to rearrange their execution intervals within their corresponding pieces.

Fix a layer and a piece $[a,b)$.
We first consider the selected entries corresponding to prefixes of this piece.
For convenience, measure time relative to the left endpoint $a$.
Thus, a job with an available prefix of duration $q$ may be scheduled anywhere within $[0,q)$.
We begin by bounding the total processing time of the selected jobs that must be completed within the first $x$ units of the piece.

\begin{lemma}\label{lem:prefix_work}
For any $x>0$, the total processing time of the selected prefix entries with available duration $q\leq x$ is at most $14x$.
\end{lemma}

\begin{proof}
Consider the list corresponding to processing times satisfying:
\[
    2^i\leq p_j<2^{i+1}
\]
Let $m_i$ denote the total fractional assignment of the entries in this list with available duration $q\leq x$.
Since the list is ordered by nondecreasing available duration, these entries form an initial segment of the list.
By Lemma~\ref{lem:matching}, at most $\lceil m_i\rceil$ entries from this segment are selected.
Consequently, their total processing time is at most:
\[
    2^{i+1}\lceil m_i\rceil
    \leq 2^{i+1}(m_i+1)
\]

Recall that every entry under consideration satisfies $q\geq 2p_j$.
Since we are considering only entries with $q\leq x$, it follows that:
\[
    2^i\leq p_j\leq\frac{x}{2}
\]

Furthermore, the original execution intervals of all entries contributing to $m_i$ lie within the first $x$ units of the piece.
Since the fractional load of the layer is at most six, their combined fractional processing time is at most $6x$.
Thus,
\[
    \sum_{2^i\leq x/2}2^im_i\leq 6x
\]

Summing the processing-time bounds over all relevant lists gives:
\begin{align*}
    \sum_{2^i\leq x/2}2^{i+1}(m_i+1)
    &=
    2\sum_{2^i\leq x/2}2^im_i
    +\sum_{2^i\leq x/2}2^{i+1}\\
    &\leq 12x+2x\\
    &=14x,
\end{align*}
where the second summation is bounded using the geometric series.
\end{proof}

We now schedule the selected prefix jobs on $28$ initially empty machines.
Process the jobs in nondecreasing order of their available durations $q$, assigning each job to the machine with the smallest total processing time assigned thus far.
Schedule each job immediately after the previously assigned jobs on that machine.

Consider a job with available duration $q$.
Since every previously scheduled job has available duration at most $q$, Lemma~\ref{lem:prefix_work} implies that their total processing time is at most $14q$.
Consequently, the least loaded machine has been assigned at most
\[
    \frac{14q}{28}=\frac{q}{2}
\]
units of processing time.
Since $p_j\leq q/2$, the job completes by time:
\[
    \frac{q}{2}+p_j\leq q
\]
Thus, every selected prefix job can be scheduled within its available prefix using at most $28$ machines.

A symmetric argument allows us to schedule the selected suffix jobs on a separate set of $28$ machines by working backwards from the right endpoint of the piece.
Since the pieces within a layer are disjoint, the same machines can be reused across all pieces of that layer.
Therefore, the jobs corresponding to lists of the third type contribute a load of at most $56$ to any individual layer at any time.

We are now ready to prove the rounding guarantee.

\begin{proof}[Proof of Lemma~\ref{lem:round}]
Consider any layer and any time $t$.
By Lemma~\ref{lem:endpoints}, the jobs scheduled at their window endpoints contribute a load of at most $18$ to the layer.
By Lemma~\ref{lem:fixed_entries}, the jobs selected from lists of the first and second types contribute a combined load of at most $24$.
Finally, the jobs selected from lists of the third type contribute a load of at most $56$.
Consequently, the total load attributed to any individual layer at any time is at most:
\[
    \underbrace{18}_{\text{Window endpoints}}
    +\underbrace{18}_{\text{Crossing cut points}}
    +\underbrace{6}_{\text{Containing midpoints}}
    +\underbrace{56}_{\text{Remaining jobs}}
    =98
\]

Furthermore, every execution interval that is moved remains within its corresponding piece.
Thus, a layer can contribute load at time $t$ only if it was originally active at $t$.

Recall that at most $\lceil f_g(t)\rceil$ layers of pool $g$ are active at time $t$.
Therefore, the combined integral load at any time $t$ is at most:
\begin{align*}
    98\sum_{g=1}^{P}\lceil f_g(t)\rceil
    &\leq 98\sum_{g=1}^{P}(f_g(t)+1)\\
    &\leq 98(F+P)
\end{align*}

Every job has been assigned a single execution interval of its required processing time within its window.
Assigning these execution intervals to machines in nondecreasing order of their start times, reusing an available machine whenever possible, yields a feasible schedule using at most $98(F+P)$ machines.
All steps of the rounding procedure can be performed deterministically in polynomial time, as detailed in Section~\ref{sec:time}.
\end{proof}

\section{Running Time and Approximation Guarantee}\label{sec:time}

We conclude by establishing that the algorithm runs in deterministic polynomial time and achieves the approximation guarantee stated in Theorem~\ref{thm:main}.

\subsection{Running Time}\label{sec:runtime}
The discretization procedure of Chuzhoy et al.~\cite[Appendix~A]{CGKN} can be performed in polynomial time and produces a polynomial number of candidate execution intervals.
Consequently, $N$ is polynomial in $n$.

Since $k\leq M\leq n$, the algorithm performs at most $n+1$ sweeps, each requiring at most $N$ LP feasibility tests.
Each such LP has a polynomial number of variables and constraints, including at most $nN$ constraints of the form~\eqref{eq:cover}.

The parameters $\alpha$, $D$, and $Q$ can be computed in polynomial time using integer arithmetic.
For $k\geq\alpha^2$, the conditional expectations required by the derandomized rounding procedure can be evaluated in polynomial time.

For $k<\alpha^2$, the LP introduced in Section~\ref{sec:balance} has polynomial size, including at most $n^3$ fork constraints.
We emphasize that the fork trees and the two-player game introduced in Section~\ref{sec:bound} are used exclusively in the analysis.

In the rounding procedure of Section~\ref{sec:round}, each pool produces at most $n$ layers, since each iteration removes at least one unit of fractional load wherever possible.
The total number of entries is therefore polynomial in $n$.
Furthermore, the number of slots is at most $n$ plus the number of lists, since each list contains at most one partially filled slot.
Consequently, the bipartite matching instance has polynomial size, and the remaining scheduling operations can be performed in polynomial time.

All LPs can be solved deterministically in polynomial time with solutions of polynomial encoding length.
The subsequent arithmetic operations preserve polynomial encoding length, since layer construction uses only additions, subtractions, and comparisons on a common denominator, and normalization is performed a constant number of times.

Thus, the entire algorithm runs in deterministic polynomial time.

\subsection{Proof of Theorem~\ref{thm:main}}
\label{sec:main_proof}

\begin{proof}[Proof of Theorem~\ref{thm:main}]
Recall that $\alpha$ is the smallest integer greater than or equal to two satisfying:
\[
    \alpha^{\alpha^3}\geq N
\]
Consequently, $\log_\alpha N\leq\alpha^3$ and, since $N$ is polynomial in $n$, we have:
\[
    \alpha=O\left(
        \left(\frac{\log n}{\log\log n}\right)^{1/3}
    \right)
\]
Furthermore, by Lemma~\ref{lem:rank}, we have:
\[
    1\leq k\leq M\leq 3\OPT
\]

We consider two cases based on the value of $k$.

\medskip
\noindent
\textbf{Case 1.} $k\geq\alpha^2$.

As established in Section~\ref{sec:large_k}, applying the derandomized rounding procedure to the fractional schedule obtained during sweep $k+1$ yields an integral schedule using
\[
    O\left(\alpha k+\log_\alpha N\right)
\]
machines.

Since $\log_\alpha N\leq\alpha^3$ and $k\geq\alpha^2$, we have:
\[
    \log_\alpha N\leq\alpha^3\leq \alpha k
\]
Consequently, the number of machines required is:
\[
    O(\alpha k)=O(\alpha \OPT)
\]

\medskip
\noindent
\textbf{Case 2.} $k<\alpha^2$.

By Lemma~\ref{lem:lp_bound}, the optimal objective value of the LP introduced in Section~\ref{sec:balance} satisfies:
\[
    Z=O(\alpha M)
\]
Applying Lemma~\ref{lem:apply} yields an integral schedule using
\begin{align*}
    O(Z+\alpha k)
    &=O(\alpha M+\alpha k)\\
    &=O(\alpha M)\\
    &=O(\alpha \OPT)
\end{align*}
machines.

\medskip

Thus, in either case, the algorithm constructs a feasible schedule using $O(\OPT\alpha)$ machines.
Together with the running-time analysis in Section~\ref{sec:runtime}, this establishes a deterministic polynomial-time
\[
    O\left(
        \left(\frac{\log n}{\log\log n}\right)^{1/3}
    \right)
\]
approximation algorithm for nonpreemptive machine minimization.
\end{proof}

\section*{Use of Generative AI}
OpenAI's ChatGPT was used extensively in the development of the algorithm and its proofs, the exploration of alternative approaches, the search for counterexamples, and the preparation of this manuscript.

\end{document}